\pdfoutput=1
\documentclass[twocolumn]{aastex702}

\received{2026 December 19}
\submitjournal{\apj}

\newcommand{\Lx}{L_{\rm X}}
\newcommand{\Lbol}{L_{\rm bol}}
\newcommand{\Prot}{P_{\rm rot}}
\newcommand{\Porb}{P_{\rm orb}}
\newcommand{\Teff}{T_{\rm eff}}
\newcommand{\tcool}{t_{\rm cool}}
\newcommand{\tsys}{t_{\rm sys}}
\newcommand{\Msun}{M_\odot}
\newcommand{\Rsun}{R_\odot}
\newcommand{\LxLbol}{\log\left(\Lx/\Lbol\right)}

\usepackage{graphicx}
\usepackage{enumitem}
\usepackage{amsmath,amssymb}

\shorttitle{Wide-Binary Dwarf Carbon Stars with Chandra and HST}
\shortauthors{Roulston et al.}

\begin{document}

\title{Spin Me Right Round: Accretion Spin-up and Spin-down in Wide-Binary Dwarf Carbon Stars}

\correspondingauthor{B. R. Roulston (broulsto@clarkson.edu)}

\author[orcid=0000-0002-9453-7735,gname=Benjamin,sname=Roulston]{Benjamin R. Roulston}
\affiliation{Department of Physics, Clarkson University, 8 Clarkson Ave, Potsdam, NY 13699, USA}
\affiliation{Institute for STEM Education, Clarkson University, 8 Clarkson Ave, Potsdam, NY 13699, USA}
\email{broulsto@clarkson.edu}

\author[orcid=0009-0008-7567-2262,gname=Alexander,sname=Rosmarino]{Alexander Rosmarino}
\affiliation{Department of Physics, Clarkson University, 8 Clarkson Ave, Potsdam, NY 13699, USA}
\email{rosmarap@clarkson.edu}

\author[orcid=0009-0006-8276-4996,gname=Lucas,sname={Borges Ferreira da Rocha}]{Lucas Borges Ferreira da Rocha}
\affiliation{Department of Physics, Clarkson University, 8 Clarkson Ave, Potsdam, NY 13699, USA}
\email{ferreilb@clarkson.edu}

\author[orcid=0009-0008-2547-8322,gname=Arnaud,sname=Soulard]{Arnaud Soulard}
\affiliation{Department of Physics, Clarkson University, 8 Clarkson Ave, Potsdam, NY 13699, USA}
\email{soularah@clarkson.edu}

\author[orcid=0000-0002-8179-9445,gname=Paul,sname=Green]{Paul J. Green}
\affiliation{Center for Astrophysics $|$ Harvard \& Smithsonian, 60 Garden Street, Cambridge, MA 02138, USA}
\email{pgreen@sao.si.edu}

\author[orcid=0000-0002-6752-2909,gname=Rodolfo,sname=Montez]{Rodolfo Montez Jr.}
\affiliation{Center for Astrophysics $|$ Harvard \& Smithsonian, 60 Garden Street, Cambridge, MA 02138, USA}
\email{rodolfo.montez@sao.si.edu}

\author[orcid=0000-0002-0210-2276,gname=Jeremy,sname=Drake]{Jeremy J. Drake}
\affiliation{Lockheed Martin Advanced Technology Center, 3251 Hanover Street, Palo Alto, CA 94304, USA}
\affiliation{Lockheed Martin Solar and Astrophysics Laboratory, 3251 Hanover Street, Palo Alto, CA 94304, USA}
\email{jdrake@sao.si.edu}

\begin{abstract}
Dwarf carbon (dC) stars are main-sequence stars that accreted carbon-rich material and angular momentum from a former asymptotic giant branch (AGB) companion, now a white dwarf (WD).
All X-ray-detected dCs with known rotation periods are in short-period binaries, where tidal locking rather than accretion may set their spin.
We present Chandra and Hubble observations of three dCs in wide astrometric binaries ($\Porb=2.2$--11.4\,yr), where rapid rotation must come from accretion.
Only LP~225-12 is detected ($\LxLbol=-4.01^{+0.19}_{-0.23}$); its 15.3\,day rotation period and X-ray luminosity are consistent with the unsaturated rotation--activity relation of M dwarfs.
Its ultraviolet-detected WD companion has $\Teff\approx8200$\,K, a cooling age of 0.8\,Gyr, and a mass of 0.48--0.50\,$\Msun$, at or just below the $\approx0.53\,\Msun$ minimum for a carbon AGB remnant.
Stellar models that become carbon-rich without Roche-lobe overflow require a metal-poor ($[{\rm Fe/H}]\lesssim-1.5$), $\approx$0.85--1.1\,$\Msun$ progenitor whose AGB evolution was cut short by mass transfer, and a system age of 5--11\,Gyr.
LP~225-12 rotates like a $\sim$1\,Gyr-old M dwarf, as expected if accretion reset its rotation 0.8\,Gyr ago, and standard magnetic-braking models reproduce its period.
HE~2115$-$0709 and LP~758-43, whose mass transfer ended $\gtrsim2$\,Gyr ago, are undetected ($\LxLbol<-3.8$ and $<-3.7$), excluding saturated emission; LP~758-43 has a candidate 45.7\,day period, as expected from magnetic braking.
Wide-orbit dCs thus appear to be spun up by accretion and then brake normally, and should fade below $\LxLbol\approx-4$ within $\sim$1--2\,Gyr.
\end{abstract}


\section{Introduction} \label{sec:intro}
Dwarf carbon (dC) stars are main-sequence stars that show the molecular absorption bands of C$_2$, CN, and CH in their optical spectra, signatures that require a photospheric C/O ratio above unity.
In single stars, carbon is brought to the surface only during the thermally pulsing (TP)-AGB phase, when the third dredge-up mixes the products of He-shell burning into the envelope.
A main-sequence star cannot have done this itself, so the discovery of the first dC, \object[G 77-61]{G77-61} \citep{Dahn1977}, was a puzzle: its carbon must have come from somewhere else.
Since then, hundreds of dCs have been found in large spectroscopic surveys \citep[e.g.,][]{Green2013, Roulston2025}, and dCs are now known to be the most numerous type of carbon star in the Galaxy \citep{Roulston2025}.

\subsection{Binary Formation of dCs} \label{sec:intro_binary}
In the mass-transfer scenario, the dC progenitor has a more massive companion that evolved through the TP-AGB, became a carbon star itself, and lost its carbon-enriched envelope in a slow, dense wind.
The proto-dC accretes part of this wind, raising its own surface C/O above unity, while the AGB star's remaining core becomes a WD that then cools, usually beyond detection in the optical.
Several lines of evidence support this picture: G77-61 is a 245\,day binary \citep{Dearborn1986}; a handful of dCs show a hot WD in their optical spectra; radial velocity surveys imply a binary fraction near unity \citep{Whitehouse2018, Roulston2019}; and \citet{Harris2018} found three dCs to be astrometric binaries with periods of 1.23, 3.21, and 11.35\,yr.

dCs can also be found in short-period orbits.
\citet{Miszalski2013} found a 1.16\,day dC binary at the center of a planetary nebula, and photometric surveys have since found dozens of dCs with periods of days or less \citep{Margon2018, Roulston2021, Whitehouse2021, McLennan2026}.
These systems have most likely passed through a common-envelope phase, while the dCs with orbital periods of years probably accreted their carbon via wind accretion or wind Roche-lobe overflow \citep{Mohamed2007} without significant orbital shrinkage.

\subsection{dC Rotation and Activity} \label{sec:intro_rotact}
Main-sequence stars with convective envelopes spin down as they age through magnetized winds \citep[e.g.,][]{Skumanich1972}, and their chromospheric and coronal activity declines with their rotation.
Since dCs belong mostly to the older thick-disk and halo populations \citep{Green2013}, we would expect them to be slow rotators with weak activity.
However, dCs are not single stars.
The accretion of a slow, massive AGB wind is expected to spin up a low-mass companion to rotation periods as short as $\sim$10\,hr \citep{Jeffries1996}, and \citet{Matrozis2017} showed that the accretors in barium (Ba) star and $s$-process-rich carbon-enhanced metal-poor (CEMP-s) star systems (and by extension dCs) must shed angular momentum efficiently to accrete enough material to change their surface abundances.
Accretion should therefore rejuvenate the magnetic dynamo of the dC.
Since M dwarfs remain active for $\sim$1--5\,Gyr \citep{West2008}, a spun-up dC might stay active for a comparable time after mass transfer ends.

\citet{Green2019} tested this with a Chandra pilot study of six dCs chosen for H$\alpha$ emission or a visible hot WD, and detected all six, with X-ray luminosities consistent with rapid rotation.
\citet{Roulston2022} then observed the five nearest dCs, regardless of their activity, and detected two.
With rotation periods now measured for many dCs from Zwicky Transient Facility \citep[ZTF;][]{Bellm2019, Masci2019} light curves \citep{Roulston2021, Whitehouse2021, McLennan2026}, the X-ray-detected dCs from both samples were found to be fast rotators in or near the saturated regime, where stars reach an observed maximum of $\Lx\approx10^{-3}\,\Lbol$ regardless of rotation period \citep{Pizzolato2003, Wright2011}.
However, these dCs all have periods of days or less, and in such close binaries the dC is probably tidally locked to the orbit, so their rapid rotation and activity may have nothing to do with accretion.

Tidal synchronization of low-mass main-sequence stars is effective only for orbital periods of up to a few weeks \citep{Zahn1977, MeibomMathieu2005}, so in orbits of years, the dC's spin is set by accretion and magnetic braking alone.
As \citet{Roulston2022} noted, dCs in orbits of a year or more are the best systems in which to test whether accretion alone can spin up the dC and rejuvenate its activity.
Similar rejuvenation is seen in hotter post-mass-transfer stars: FGK stars with WD companions rotate rapidly soon after mass transfer and then spin down roughly like normal stars, with the WD cooling age as the clock \citep{Leiner2018}, and rapidly rotating ``blue lurkers'' on the main sequence of the 4\,Gyr cluster \object[M 67]{M67} are thought to have been spun up by mass transfer \citep{Leiner2019}. Wide dCs extend this test to M dwarfs.
They are uniquely suited to it: their carbon proves that they accreted from the WD progenitor, whereas a spot-modulation period in an ordinary M dwarf with a wide WD companion cannot be attributed to accretion.
Among other chemically tagged post-mass-transfer stars, such as Ba, CH, and CEMP-s dwarfs and blue lurkers, the accretors are FGK stars; dCs extend these samples to M-dwarf masses.

The WD companion's cooling age, $\tcool$, measures the time since it left the AGB, and so the time since mass transfer ended.
Because the WD progenitor had to complete its full main-sequence and giant evolution before it could transfer carbon, the total age of the system, $\tsys$, is the progenitor's lifetime plus $\tcool$, and can be much longer than $\tcool$.
A dC that was spun up at the end of mass transfer should then rotate, and be as active, as a normal M dwarf of age $\tcool$, rather than one of age $\tsys$. The WD cooling age therefore tells us when the spin-up happened.

In this paper we present joint Chandra and Hubble Space Telescope (HST) observations of three dCs in wide astrometric binaries (Chandra Cycle 25 program 25200011 and HST program 17574).
In Section~\ref{sec:sample} we describe the sample and our adopted distances.
Section~\ref{sec:xray} presents the X-ray observations, variability, and rotation--activity relation; Section~\ref{sec:hst} presents the HST ultraviolet imaging, spectral energy distributions (SEDs), and WD companions, including dynamical WD masses from the Gaia astrometric orbits.
In Section~\ref{sec:ages} we derive total system ages, and in Section~\ref{sec:disc} we discuss accretion spin-up and spin-down in dCs.

\section{Sample Selection} \label{sec:sample}
From the spectroscopically confirmed dCs found in large surveys \citep[e.g.,][]{Green2013, Roulston2025}, we required significant Gaia DR3 parallaxes ($\varpi/\sigma_\varpi\ge10$) and $G$-band fluxes ($f/\sigma_f\ge100$) and selected the 14 with astrometric orbital solutions from Gaia DR3 \citep{GaiaDR3} or \citet{Harris2018}, nine of which have orbital periods longer than one year.
Sorting these by the Chandra exposure needed to reach $\sim$50 counts if saturated ($\LxLbol\sim-3$), we proposed the five with the shortest exposures, three of which were observed with both Chandra and HST: \object[HE 2115-0709]{HE~2115$-$0709} ($\Porb=2.16$\,yr), \object[LP 758-43]{LP~758-43} (11.35\,yr), and \object[LP 225-12]{LP~225-12} (3.21\,yr).
Their adopted properties are listed in Table~\ref{tab:props}.
HE~2115$-$0709 was identified as a carbon star in the Hamburg/ESO survey \citep{Christlieb2001}, and LP~758-43 and LP~225-12 were found to be dCs by \citet{Lowrance2003} and \citet{Cruz2003}, respectively.
The Gaia DR4 BP/RP mean spectra of all three show strong C$_2$ Swan bands \citep{GaiaDR4}.

The Gaia DR3 single-star astrometric solutions for all three are poor (RUWE $=6.5$, 3.6, and 7.8), as expected for stars with significant orbital photocenter motion, and their parallaxes are biased by the unmodeled orbits.
We therefore adopt parallaxes fitted together with the orbit.
For HE~2115$-$0709 and LP~225-12 we use the Gaia DR4 two-body orbital solutions \citep{GaiaDR4, Arenou2026} ($4.540\pm0.030$ and $8.328\pm0.021$\,mas), which agree with the Gaia DR3 orbital solutions ($4.600\pm0.042$ and $8.351\pm0.029$\,mas) to within 1.3\% in distance, but differ from the DR3 single-star values (5.71 and 7.90\,mas) by $\approx$26\% and 5\%.
For LP~225-12, the 14\,yr ground-based parallax of \citet{Harris2018} ($8.99\pm0.24$\,mas) is $2.7\sigma$ larger.
The 11.35\,yr orbit of LP~758-43 is longer than the 5.5\,yr DR4 baseline, so we adopt the parallax from our fit to its Gaia DR4 epoch astrometry with the period of \citet{Harris2018} ($6.839\pm0.038$\,mas; Section~\ref{sec:orbits}), which agrees with their parallax ($7.20\pm0.33$\,mas) at the $1.1\sigma$ level.

Table~\ref{tab:props} also lists the Galactic kinematics of the three dCs, computed from the Gaia DR4 proper motions and radial velocities \citep{GaiaDR4}, the adopted distances, and the solar motion of \citet{Schonrich2010}.
LP~758-43 has thick-disk kinematics, with a space velocity of $\approx$200\,km\,s$^{-1}$ relative to the local standard of rest and a thick-disk-to-thin-disk membership ratio of $\sim10^4$ \citep{Bensby2014}.
HE~2115$-$0709 and LP~225-12, with space velocities of 79 and 99\,km\,s$^{-1}$, lie near the thin/thick-disk boundary (membership ratios $\approx$0.3).
The Gaia DR4 radial velocity of LP~225-12, $-25\pm18$\,km\,s$^{-1}$, is the first measured for this star; within its uncertainty the membership ratio ranges from 0.2 to 1.2.

\begin{deluxetable*}{lcccccccccccccc}
\tabletypesize{\scriptsize}
\tablewidth{0pt}
\tablecolumns{15}
\tablecaption{Adopted System Properties\label{tab:props}}
\tablehead{\colhead{dC} & \colhead{$\varpi$} & \colhead{$d$} & \colhead{$P_{\rm orb}$} & \colhead{$T_{\rm eff,dC}$} & \colhead{$\log L_{\rm bol}/L_\odot$} & \colhead{$M_{\rm dC}$} & \colhead{$M_{\rm WD}$} & \colhead{$T_{\rm eff,WD}$} & \colhead{$t_{\rm cool}$} & \colhead{$t_{\rm sys}$} & \colhead{$P_{\rm rot}$} & \colhead{RV} & \colhead{$v_{\rm tot}$} & \colhead{TD/D}\\
\colhead{} & \colhead{(mas)} & \colhead{(pc)} & \colhead{(yr)} & \colhead{(K)} & \colhead{} & \colhead{($M_\odot$)} & \colhead{($M_\odot$)} & \colhead{(K)} & \colhead{(Gyr)} & \colhead{(Gyr)} & \colhead{(d)} & \colhead{(km\,s$^{-1}$)} & \colhead{(km\,s$^{-1}$)} & \colhead{}}
\startdata
HE 2115$-$0709 & 4.540 & 220.2 & 2.16 & 3700 & $-1.16$ & $0.58$ & $0.61\pm0.03$ & $<$6462 & $>$2.1 & $>$2.5 & \nodata & $-62\pm6$ & 79 & 0.34 \\
LP 758-43 & 6.839 & 146.2 & 11.35 & 3600 & $-1.62$ & $0.43$ & $0.75\pm0.04$ & $<$6048 & $>$4.2 & $>$4.3 & 45.70 & $-115\pm8$ & 198 & $10^{4}$ \\
LP 225-12 & 8.328 & 120.1 & 3.21 & 3500 & $-1.99$ to $-1.78$ & $0.36$ & $0.52\pm0.03$ & 8200 & 0.79 & 5--11 & 15.29 & $-25\pm18$ & 99 & 0.32 \\
\enddata
\tablecomments{$\varpi$: Gaia DR4 orbital solutions, or our fit to the DR4 epoch astrometry for LP~758-43 (Section~\ref{sec:sample}). $P_{\rm orb}$: Gaia DR4, or \citet{Harris2018} for LP~758-43. $T_{\rm eff,dC}$: best BT-Settl model (approximate for carbon-rich atmospheres); $L_{\rm bol}$: integral of that model at the adopted distance (Section~\ref{sec:sed}); the range for LP~225-12 excludes/includes its infrared excess, and we use $-1.91$, from a fit of the dC model alone to all optical and infrared bands, for $L_X/L_{\rm bol}$. $M_{\rm dC}$: \citet{Mann2019} $M_{K_s}$ relation. $M_{\rm WD}$: dynamical (Section~\ref{sec:orbits}); the joint dynamical and ultraviolet mass of LP~225-12 is 0.48--0.50\,$M_\odot$. $T_{\rm eff,WD}$, $t_{\rm cool}$: measured (LP~225-12) or $3\sigma$ limits (Section~\ref{sec:wd}). $t_{\rm sys}$: lower limits from single-star IFMRs (Section~\ref{sec:ages}), or for LP~225-12 the range from the closest MIST donors (Section~\ref{sec:donor}). $P_{\rm rot}$: Section~\ref{sec:periods}; candidate for LP~758-43. RV: Gaia DR4 (for HE~2115$-$0709, the systemic velocity of its spectroscopic orbit). $v_{\rm tot}$: relative to the local standard of rest \citep{Schonrich2010}. TD/D: thick-to-thin-disk membership ratio \citep{Bensby2014}.}
\end{deluxetable*}

\section{X-Ray Observations and Analysis} \label{sec:xray}
All of our Chandra observations were taken with ACIS-S on the S3 chip in timed-exposure FAINT mode: ObsID \dataset[28361]{https://doi.org/10.25574/28361} for HE~2115$-$0709 (2024 July 29; 21.8\,ks), \dataset[28362]{https://doi.org/10.25574/28362} for LP~758-43 (2024 August 5; 30.2\,ks), and \dataset[28363]{https://doi.org/10.25574/28363}, \dataset[29239]{https://doi.org/10.25574/29239}, and \dataset[29240]{https://doi.org/10.25574/29240} for LP~225-12 (2024 January 31 to February 1; 18.8, 18.5, and 10.0\,ks), where the exposure times are corrected for deadtime.
We reprocessed the event files with the CIAO \citep{CIAO} \texttt{chandra\_repro} script and analyzed them with CIAO~4.18 and Sherpa.

For each ObsID we used a circular source aperture of $2''$ centered on the Gaia DR4 position propagated to the observation epoch, and an annulus of 15--$60''$ for the background.
We extracted source and background spectra and point-source-corrected responses with \texttt{specextract}.
We consider a dC detected when the no-source probability \citep[][Appendix A2]{Weisskopf2007} is $<0.0027$, equivalent to approximately $2.78\sigma$ for a one-sided Gaussian test.
For detections we report 68\% Bayesian intervals on the net counts, and for non-detections $3\sigma$ upper limits, both following \citet{Kraft1991}.
As none of our sources have enough counts for a spectral fit, we follow \citet{Green2019} and \citet{Roulston2022} and convert counts to unabsorbed fluxes assuming an optically thin APEC plasma \citep{Smith2001} with a temperature of 2, 4, or 10\,MK. We include absorption (TBabs; \citealt{Wilms2000}) only for the most distant dC, HE~2115$-$0709, with $N_{\rm H}=1.1\times10^{20}$\,cm$^{-2}$, which changes its fluxes by less than 0.04\,dex.
Our results in the 0.5--8.0\,keV band are listed in Table~\ref{tab:xray}.

Only LP~225-12 is detected, with six counts against an expected background of 0.79 when its three ObsIDs are combined.
To check that these photons come from the dC, we measured the absolute astrometry of each LP~225-12 ObsID from the brightest X-ray source on the chip, which has a Gaia DR4 counterpart (Gaia DR4 1382089895691676288, 128 counts, $2\farcm3$ off-axis, negligible proper motion); its events are offset from Gaia by $0\farcs5$--$0\farcs9$, mostly in right ascension.
After correcting for these offsets, three of the four soft (0.5--2.5\,keV) events lie within $0\farcs8$ of the dC, consistent with the on-axis PSF, while the two events above 2.5\,keV lie $1\farcs5$--$2''$ away and may be background: with 0.53 background counts expected above 2.5\,keV in the aperture, the probability of two or more background events is 10\%; excluding them would lower the flux of LP~225-12 by $\approx$0.2\,dex, within its uncertainty. A WD as cool as that in LP~225-12 (Section~\ref{sec:wd}) is not expected to emit X-rays, so we attribute them to the dC.
HE~2115$-$0709 (0 counts) and LP~758-43 (1 count) are not detected, with $3\sigma$ upper limits of $\LxLbol<-3.79$ and $<-3.72$ for 10\,MK (Table~\ref{tab:xray} also gives the limits for 2 and 4\,MK).
For LP~225-12, an intermediate 4\,MK plasma, typical of unsaturated M-dwarf coronae, gives $\LxLbol=-3.62^{+0.19}_{-0.23}$.
Had HE~2115$-$0709 and LP~758-43 been saturated ($\LxLbol\sim-3$), we would have expected $\sim$50 counts from each; for coronal temperatures of 4--10\,MK, none of the three dCs is saturated.

\begin{deluxetable*}{lcccccccccc}
\tabletypesize{\scriptsize}
\setlength{\tabcolsep}{2.5pt}
\tablewidth{0pt}
\tablecaption{X-Ray Results (0.5--8\,keV)\label{tab:xray}}
\tablehead{\colhead{dC} & \colhead{Exp.} & \colhead{$N_{\rm src}$} & \colhead{$B$} & \multicolumn{2}{c}{2\,MK} & \multicolumn{2}{c}{4\,MK} & \multicolumn{2}{c}{10\,MK} & \colhead{Ro}\\
\cline{5-6} \cline{7-8} \cline{9-10}
\colhead{} & \colhead{} & \colhead{} & \colhead{} & \colhead{$F_X$} & \colhead{$\log L_X/L_{\rm bol}$} & \colhead{$F_X$} & \colhead{$\log L_X/L_{\rm bol}$} & \colhead{$F_X$} & \colhead{$\log L_X/L_{\rm bol}$} & \colhead{}\\
\colhead{} & \colhead{(ks)} & \colhead{(ct)} & \colhead{(ct)} & \colhead{($10^{-15}$\,erg\,s$^{-1}$\,cm$^{-2}$)} & \colhead{} & \colhead{($10^{-15}$\,erg\,s$^{-1}$\,cm$^{-2}$)} & \colhead{} & \colhead{($10^{-15}$\,erg\,s$^{-1}$\,cm$^{-2}$)} & \colhead{} & \colhead{}}
\startdata
HE 2115$-$0709 & 21.8 & 0 & 0.42 & $<102.10$ & $<-2.65$ & $<18.82$ & $<-3.39$ & $<7.38$ & $<-3.79$ & $\gtrsim$0.2 \\
LP 758-43 & 30.2 & 1 & 0.61 & $<93.00$ & $<-2.59$ & $<17.28$ & $<-3.32$ & $<6.81$ & $<-3.72$ & 1.11 \\
LP 225-12 & 47.3 & 6 & 0.79 & $33.17^{+18.02}_{-13.70}$ & $-2.91^{+0.19}_{-0.23}$ & $6.51^{+3.54}_{-2.69}$ & $-3.62^{+0.19}_{-0.23}$ & $2.66^{+1.45}_{-1.10}$ & $-4.01^{+0.19}_{-0.23}$ & 0.30 \\
\enddata
\tablecomments{Exp.: deadtime-corrected exposure time. $N_{\rm src}$: counts in a $2''$ radius; $B$: expected background counts. $F_X$: unabsorbed flux for an APEC plasma of the given temperature, with absorption only for HE~2115$-$0709 (Section~\ref{sec:xray}); detections give 68\% Bayesian intervals, non-detections $3\sigma$ upper limits \citep{Kraft1991}. LP~225-12 combines its three ObsIDs. Ro uses $\tau$ from \citet{Wright2018}; for LP~758-43 it uses the candidate Gaia period (Section~\ref{sec:periods}).}
\end{deluxetable*}

\subsection{X-Ray Variability} \label{sec:xvar}
We tested each ObsID for variability with the Gregory--Loredo algorithm (CIAO \texttt{glvary}), and for LP~225-12 also the three ObsIDs combined.
All give a variability index of 0 (not variable).
Five of the six counts from LP~225-12 arrive in ObsID 29239, but with so few counts we can only rule out strong variability, so its $\Lx$ is an average over the three observations.

\subsection{Rotation Periods} \label{sec:periods}
We searched for photometric rotation periods using ZTF light curves \citep{Bellm2019, Masci2019} within $2''$ of each dC (after correcting for proper motion), cleaned of flagged and outlying points.
We computed Lomb--Scargle periodograms \citep{Lomb1976, Scargle1982, VanderPlas2018} for each filter from 0.05 to 100\,days, using the \citet{Baluev2008} false-alarm probabilities.
LP~225-12 shows a strong signal at 15.29\,days in both $g$ and $r$, with false-alarm probabilities of $6\times10^{-18}$ and $2\times10^{-32}$ and a semi-amplitude of $\approx$7 parts per thousand (ppt).
The period is distinct from the half-synodic-month (14.77\,day) systematic in ZTF: none of 17 field stars within $8'$ of LP~225-12 with similar $G$ magnitude and light-curve sampling shows a signal at 15.29\,days (peak powers $\lesssim$0.01, compared with 0.06--0.09 for LP~225-12), although several show weak $g$-band peaks at 14.75\,days.
We attribute the signal to rotational modulation by starspots, as is typical of M dwarfs.
We find no significant periodicity for HE~2115$-$0709 or LP~758-43.

We also obtained forced photometry of all three dCs from the Asteroid Terrestrial-impact Last Alert System \citep[ATLAS;][]{Tonry2018, Heinze2018} from 2015 to 2026, giving $\approx$1000 nights per star in the $c$ and $o$ filters.
LP~225-12 shows its strongest peak at $15.31\pm0.05$\,days (false-alarm probability $6\times10^{-8}$), independently confirming the ZTF period, with a semi-amplitude of 3--8\,ppt and a phase that agrees with contemporaneous ZTF data.
HE~2115$-$0709 and LP~758-43 show no significant peak between 1 and 100\,days, and injection tests exclude signals that stay coherent over the full 11\,yr with semi-amplitudes above 8 and 5\,ppt, respectively.

We also examined the Transiting Exoplanet Survey Satellite (TESS) full-frame images of all three dCs (ten sectors in total), none of which was observed at 2-minute cadence.
Because the Quick-Look Pipeline light curves \citep{Huang2020} scatter by 10--60\,ppt per hour at these magnitudes, we extracted our own light curves with \texttt{unpopular} \citep{Hattori2022} and TGLC \citep{HanBrandt2023}.
Injection tests show that we would detect any signal with a period of 0.3--5\,days and a semi-amplitude above 2--4\,ppt, and none is present.
At 15\,days, however, the detrending removes 20--80\% of an injected signal, so TESS cannot test the 15.3\,day period.

Finally, Gaia DR4 provides $G$-band epoch photometry over 5.5\,yr \citep{GaiaDR4}, which we searched with the same periodogram after removing transits flagged by the variability pipeline (Figure~\ref{fig:orbits}).
LP~225-12 shows its strongest peak at 15.35\,days, again confirming the ground-based period.
LP~758-43 shows a significant signal at $45.70$\,days (false-alarm probability $2\times10^{-6}$, semi-amplitude 5.6\,ppt).
The ATLAS $o$-band data over the same span show a $4.0\pm0.9$\,ppt signal at this period, in phase with Gaia, but the period is not recovered in a blind search of the ZTF or ATLAS data, and over the full 11\,yr ATLAS span its amplitude is only $0.7\pm0.6$\,ppt, as expected if the spot pattern evolves.
We therefore treat 45.70\,days as a candidate rotation period of LP~758-43; with ${\rm Ro}=1.1$ it would place the star well into the unsaturated regime.
HE~2115$-$0709 shows no peak with a false-alarm probability below $10^{-3}$.

\subsection{Rotation--Activity Relationship} \label{sec:rotact}
\begin{figure*}
\centering
\includegraphics[width=\textwidth]{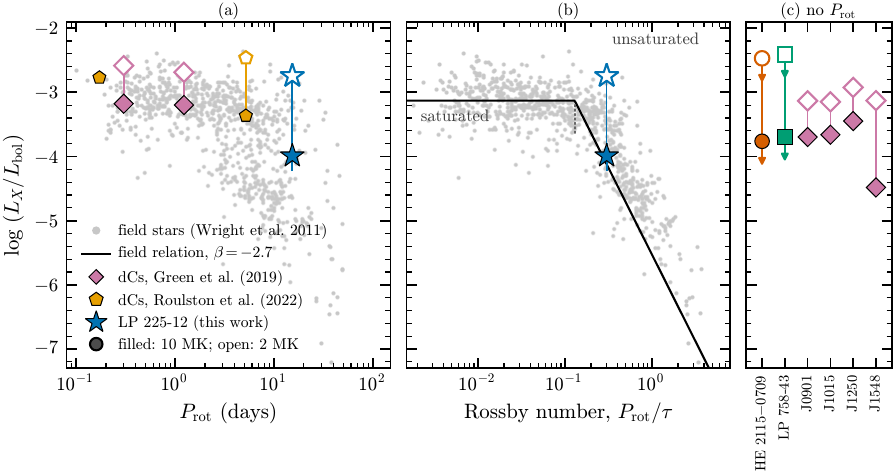}
\caption{The short-period, tidally locked dCs are saturated, while LP~225-12 is consistent with the unsaturated field relation. (a) $\LxLbol$ vs.\ rotation period for the field stars of \citet{Wright2011} (gray), the dCs of \citet{Green2019} (purple diamonds; 0.3--3\,keV) and \citet{Roulston2022} (orange pentagons), and LP~225-12 (blue star; 0.3--8\,keV, to match \citealt{Roulston2022}, giving $\LxLbol=-3.99$ rather than the 0.5--8\,keV value of $-4.01$ in Table~\ref{tab:xray}). Filled and open symbols use 10 and 2\,MK plasmas, respectively. (b) The same vs.\ Rossby number, with the field relation ($\log R_{X,{\rm sat}}=-3.13$, ${\rm Ro}_{\rm sat}=0.13$, slope $-2.70$). (c) dCs without a firm rotation period: $3\sigma$ upper limits (0.3--8\,keV) for HE~2115$-$0709 and LP~758-43 (arrows) and the \citet{Green2019} dCs. \label{fig:rotact}}
\end{figure*}

In Figure~\ref{fig:rotact} we show our dCs on the rotation--activity diagram, together with the field stars of \citet{Wright2011} and the dCs of \citet{Green2019} and \citet{Roulston2022} with rotation periods from \citet{Roulston2021}.
We compute Rossby numbers, ${\rm Ro}=\Prot/\tau$, with the convective turnover time $\tau$ of \citet{Wright2018}, using $V$ derived from Gaia DR3 photometry \citep{Riello2021} and 2MASS $K_s$; we note that the $V-K_s$ colors of dCs are affected by their carbon bands, so these values are approximate.
For LP~225-12 we find $\tau=50.5$\,days and ${\rm Ro}=0.30$.
At this Rossby number, the field relation predicts $\LxLbol=-4.12$, consistent with our measured $-4.01^{+0.19}_{-0.23}$ for 10\,MK.
Computing $\tau$ from the dC mass instead \citep[$\tau=68$\,days for $0.36\,\Msun$;][]{Wright2018} gives ${\rm Ro}=0.23$ and a predicted $\LxLbol=-3.8$, or ${\rm Ro}=0.16$ and $-3.4$ for $M_{\rm dC}=0.25\,\Msun$ (Section~\ref{sec:orbits}). Since the dC mass is itself based on $K_s$, these are not fully independent, but all of these estimates place LP~225-12 in or near the unsaturated regime.
The turnover time is especially uncertain near the fully convective boundary: \citet{Gossage2025} find empirical values of $135\pm10$\,days at $0.38\,\Msun$ and $240\pm50$\,days at $0.30\,\Msun$ for stars of roughly solar metallicity, which would give ${\rm Ro}\approx0.06$--0.11, at or inside their saturation threshold (${\rm Ro}=0.11$), and a predicted $\LxLbol\approx-3.1$.
The measured $\LxLbol$ is fainter than this by $\approx$0.9\,dex for 10\,MK and $\approx$0.5\,dex for 4\,MK, compared with a scatter of 0.4\,dex about their relation.
LP~225-12 is therefore likely an ordinary, unsaturated rotator.
On the same relation, the upper limits for HE~2115$-$0709 and LP~758-43 imply ${\rm Ro}\gtrsim0.2$, or $\Prot\gtrsim8$--9\,days, consistent with the candidate period of LP~758-43 (${\rm Ro}=1.1$).
In contrast, the X-ray-detected dCs of \citet{Green2019} and \citet{Roulston2022} with known periods all rotate in $\lesssim$5\,days and lie at or near saturation.

\section{HST Ultraviolet Observations and the White Dwarf Companions} \label{sec:hst}
\begin{deluxetable*}{lcccccc}
\tabletypesize{\scriptsize}
\setlength{\tabcolsep}{3pt}
\tablewidth{0pt}
\tablecaption{HST Ultraviolet Photometry\label{tab:hst}}
\tablehead{\colhead{dC} & \multicolumn{2}{c}{WFC3/UVIS F225W} & \multicolumn{2}{c}{ACS/SBC F140LP} & \multicolumn{2}{c}{ACS/SBC F165LP}\\
\cline{2-3} \cline{4-5} \cline{6-7}
\colhead{} & \colhead{rate} & \colhead{$\langle f_\lambda\rangle$} & \colhead{rate} & \colhead{$\langle f_\lambda\rangle$} & \colhead{rate} & \colhead{$\langle f_\lambda\rangle$}\\
\colhead{} & \colhead{(e$^-$\,s$^{-1}$)} & \colhead{($10^{-18}$\,erg\,s$^{-1}$\,cm$^{-2}$\,\AA$^{-1}$)} & \colhead{(ct\,s$^{-1}$)} & \colhead{($10^{-18}$\,erg\,s$^{-1}$\,cm$^{-2}$\,\AA$^{-1}$)} & \colhead{(ct\,s$^{-1}$)} & \colhead{($10^{-18}$\,erg\,s$^{-1}$\,cm$^{-2}$\,\AA$^{-1}$)}}
\startdata
HE 2115$-$0709 & 0.913 $\pm$ 0.032 & 5.45 $\pm$ 0.19 & 0.0227 $\pm$ 0.0033 & 0.78 $\pm$ 0.11 & 0.0078 $\pm$ 0.0022 & 1.45 $\pm$ 0.41 \\
LP 758-43 & 0.417 $\pm$ 0.029 & 2.49 $\pm$ 0.17 & 0.0087 $\pm$ 0.0023 & 0.300 $\pm$ 0.079 & 0.0017 $\pm$ 0.0014 & $<$1.3 \\
LP 225-12 & 56.31 $\pm$ 0.16 & 336.60 $\pm$ 0.96 & 0.511 $\pm$ 0.015 & 17.57 $\pm$ 0.50 & 0.484 $\pm$ 0.014 & 90.1 $\pm$ 2.6 \\
\enddata
\tablecomments{Rates are background-subtracted, before aperture correction. $\langle f_\lambda\rangle$ = rate $\times$ PHOTFLAM / EE, where EE is the encircled energy fraction; these are bandpass-averaged quantities that include the red leak of the SBC filters (Section~\ref{sec:sed}). Upper limits are $3\sigma$.}
\end{deluxetable*}

For each dC, HST program 17574 obtained one orbit of WFC3/UVIS F225W imaging (four dithered exposures totaling $\approx$2200\,s) and one orbit each of ACS/SBC F140LP and F165LP imaging (four dithered exposures each, totaling $\approx$2400\,s), following the strategy of \citet{Roulston2022}.
The two SBC filters have nearly the same red leak (the weak response of the detector to optical light),\footnote{ACS Instrument Handbook, Section 4.4: \url{https://hst-docs.stsci.edu/acsihb/chapter-4-detector-performance/4-4-the-sbc-mama}} so together they separate it from true far-ultraviolet flux.
We used the pipeline drizzled images.

\subsection{Ultraviolet Photometry} \label{sec:hstphot}
The SBC images are offset by $\approx1''$ from the Gaia DR4 positions (the WFC3 images agree to within $0\farcs15$), but the offset is the same in every visit for a given filter to within $0\farcs05$, so we measured it from the two bright SBC detections and applied it to all three dCs.

We performed aperture photometry with $0\farcs2$ radius apertures (checked against $0\farcs4$ and $0\farcs5$), applying aperture corrections from the WFC3/UVIS2 encircled energy tables and from \citet{Avila2016} for the SBC (using F150LP for F165LP, which is not tabulated).
As the SBC images are dominated by pixels with zero counts, we estimated the SBC background from the unclipped mean in a 1\farcs5--3\farcs5 annulus, since both the median and sigma-clipped estimators are biased toward zero, and we used Poisson uncertainties.
The resulting photometry is listed in Table~\ref{tab:hst}.

\subsection{Spectral Energy Distributions} \label{sec:sed}
We compiled photometry from Gaia DR4 \citep{GaiaDR4}, Pan-STARRS1 \citep{Chambers2016, Flewelling2020}, SDSS DR16 \citep{Ahumada2020}, 2MASS \citep{Skrutskie2006}, AllWISE \citep{Wright2010}, and GALEX \citep{Martin2005, Bianchi2017}, matched at the Gaia DR4 position propagated to the epoch of each survey.
For the Gaia bands we use the DR4 passbands and zero points \citep{Montegriffo2026}.
We fit BT-Settl model atmospheres \citep{Allard2012} with $\log g=5$ and $[{\rm M/H}]=0$ to $-4$, as well as blackbodies, to the optical and infrared photometry, excluding the $u$ and ultraviolet bands, which can be affected by carbon bands, chromospheric emission, and the WD.
We compare all models to the data through synthetic photometry using the full filter response curves, including the HST throughputs from STScI.
We do not subtract the red leak; it is included in the synthetic photometry of every model. This is important for the SBC filters: for a $\sim$3600\,K dC, more than 99.8\% of the predicted F140LP and F165LP counts come from red leak at wavelengths longer than 2000\,\AA, and $\approx$60\% from longer than 4000\,\AA. In F225W, 64--81\% of the counts come from wavelengths longer than 3000\,\AA.
The model fits are formally poor because the BT-Settl models lack C$_2$ and CN, but the bolometric luminosities are insensitive to the choice of model (to within 0.03--0.1\,dex) and are listed in Table~\ref{tab:props}.

\subsection{The White Dwarf Companions} \label{sec:wd}
We modeled the ultraviolet excess above the dC photosphere with DA WD model spectra \citep{Koester2010}, with radii and cooling ages from the cooling sequences of \citet{Bedard2020}, at the adopted distance of each dC.
We allowed for a 30\% systematic uncertainty in the ultraviolet flux of the dC model.

\begin{figure*}
\gridline{\fig{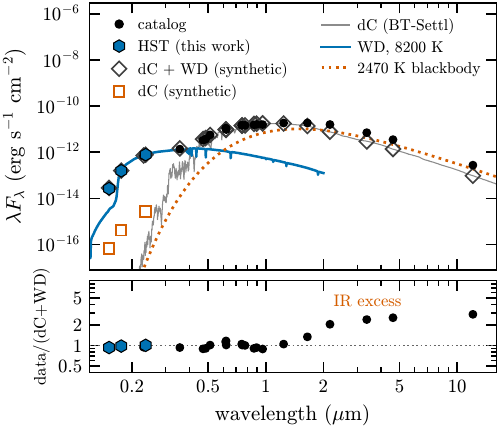}{0.5\textwidth}{(a) LP~225-12: WD detected}}
\gridline{\fig{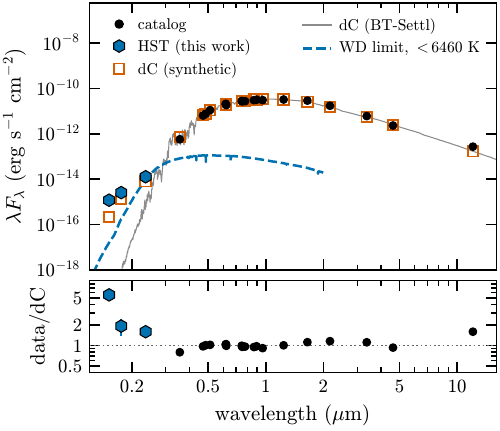}{0.5\textwidth}{(b) HE~2115$-$0709: WD not detected}
          \fig{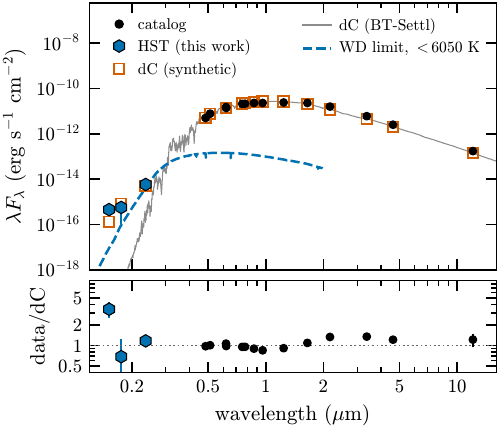}{0.5\textwidth}{(c) LP~758-43: WD not detected}}
\caption{Spectral energy distributions. Upper panels: catalog (black circles) and HST (blue hexagons) photometry, with the BT-Settl dC model (gray line). Open symbols are synthetic photometry through the full filter curves, for the dC alone (orange squares) and for dC\,+\,WD (gray diamonds, panel a only). In F140LP and F165LP the dC squares lie far above the dC spectrum because of the SBC red leak (Section~\ref{sec:sed}). Lower panels: ratio of data to the dC\,+\,WD model (a) or to the dC model (b, c). (a) In LP~225-12 the WD (solid blue line) dominates the ultraviolet, and there is an excess from $H$ through W3 (dotted line: blackbody; Section~\ref{sec:irx}). (b), (c) In HE~2115$-$0709 and LP~758-43 only F140LP is clearly in excess (Section~\ref{sec:wd}); the dashed lines show the hottest WD of the dynamical mass (Section~\ref{sec:orbits}) allowed by the ultraviolet photometry. \label{fig:sed}}
\end{figure*}

\paragraph{LP~225-12} The ultraviolet flux of LP~225-12 is 240--750 times that of the dC model fitted alone in F225W, GALEX NUV, and both SBC filters, and the $u$ band is also brighter than the dC model.
Since the WD also contributes in the blue optical, we fit the dC and the WD jointly, iterating between a dC fit to the optical and near-infrared photometry (after subtracting the WD, and excluding $K_s$ and W1--W3, which show an excess; Section~\ref{sec:irx}) and a WD fit to the ultraviolet (after subtracting the dC).
The fit converges to a dC with $\Teff\approx3500$\,K and a WD with $\Teff=8200\pm25$\,K and $R=0.0148\,\Rsun$, which corresponds to a mass of $0.47\pm0.02\,\Msun$ and a cooling age of $0.79^{+0.03}_{-0.02}$\,Gyr (Figure~\ref{fig:sed}). Here we added a 2\% calibration uncertainty in quadrature to each ultraviolet band, since the Poisson errors alone (0.3\% in F225W) are smaller than the absolute calibration of HST. If we instead fix the WD mass, the fit gives cooling ages of 0.77--0.89\,Gyr for 0.45--0.53\,$\Msun$, although a $0.53\,\Msun$ WD is disfavored by $\Delta\chi^2=15$ for this 2\% calibration floor, and by $\Delta\chi^2=6$ and 2 for floors of 3\% and 5\%.
This model reproduces all of the photometry from the far-ultraviolet through $J$ to within 17\%, and most of it to within $\sim$10\%.
Chromospheric and transition-region emission from the dC cannot account for this excess.
Such emission is concentrated in lines (e.g., \ion{Mg}{2} in F225W and \ion{C}{4} in F140LP), and in HE~2115$-$0709 and LP~758-43 it raises only F140LP, by factors of a few (below), whereas in LP~225-12 the excess is a continuum, hundreds of times the dC model in all four ultraviolet bands, that a single DA WD fits.
LP~225-12 is also less X-ray active than the saturated dCs, and the WD radius from the fit agrees with the independent dynamical mass (Section~\ref{sec:orbits}).

\paragraph{HE~2115$-$0709 and LP~758-43} For these two dCs the excess over the dC model is concentrated in F140LP (5.5 and 3.4 times the model), while F165LP and F225W exceed the dC model by at most $1.9\pm0.5$ and 1.6 times (Figure~\ref{fig:sed}). As a check, the F140LP\,$-$\,F165LP count-rate difference, in which the red leak cancels, is positive at $3.8\sigma$ for HE~2115$-$0709 and $2.6\sigma$ for LP~758-43, and far larger than that of the dC photosphere.
A cool WD cannot produce flux confined to 1400--1650\,\AA.
We instead attribute it to transition-region emission lines such as \ion{Si}{4}, \ion{C}{4}, and \ion{He}{2} from the dC itself.
If the excess is entirely line emission, it corresponds to $\log(L_{\rm line}/\Lbol)\approx-5.2$ for HE~2115$-$0709 and $-5.6\pm0.2$ for LP~758-43.
The M-dwarf rotation--activity relations of \citet{Pineda2021} for these three lines predict a total of $\approx-6.1$ for LP~758-43 at ${\rm Ro}=1.1$, $\approx$0.5\,dex lower, although its excess is only a $2.5\sigma$ measurement; HE~2115$-$0709 would need ${\rm Ro}\approx0.45$, which its X-ray limit allows.
We therefore place limits on the WD by requiring that the WD alone not exceed any measured band by more than $3\sigma$.
For the dynamical WD masses of 0.61 and $0.75\,\Msun$ (Section~\ref{sec:orbits}), this requires $\Teff<6460$\,K for HE~2115$-$0709 and $<6050$\,K for LP~758-43, corresponding to cooling ages of $>2.1$ and $>4.2$\,Gyr.

\subsection{Dynamical White Dwarf Masses} \label{sec:orbits}
\begin{figure*}
\centering
\includegraphics[width=\textwidth]{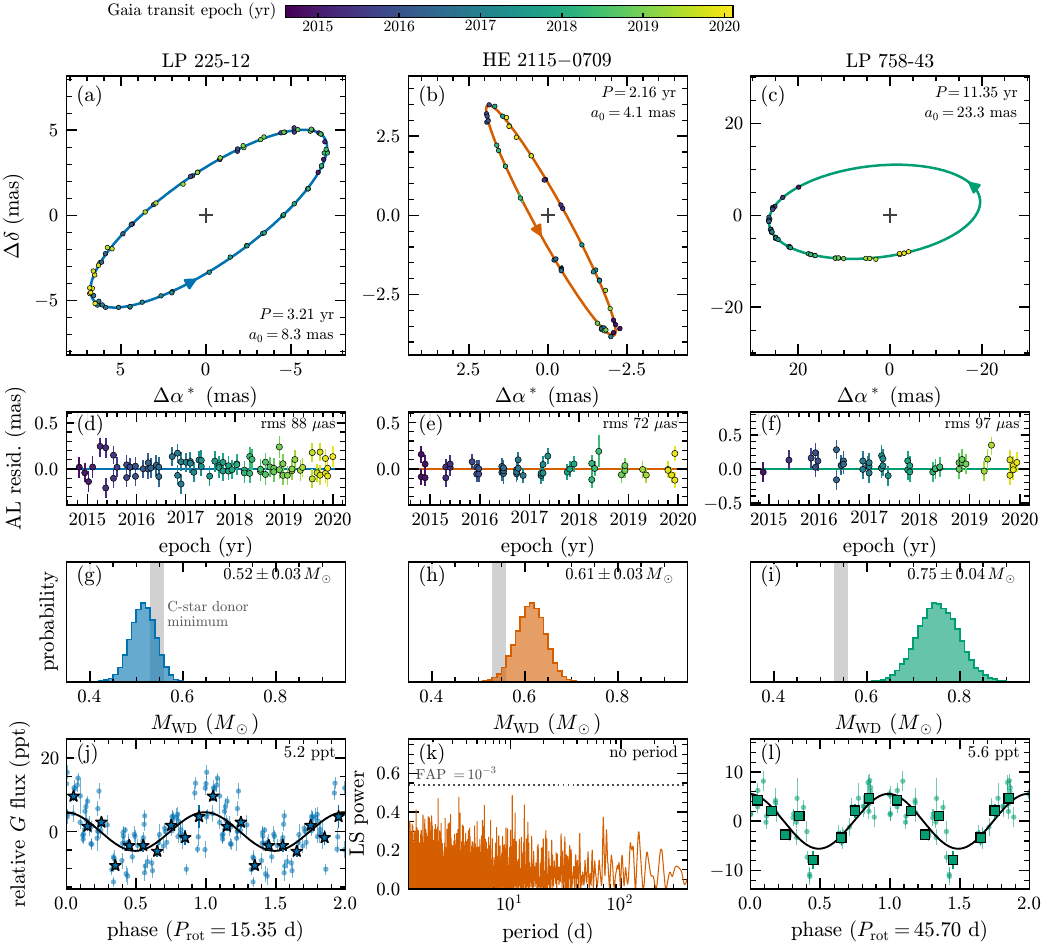}
\caption{Gaia DR4 orbits, dynamical WD masses, and rotation of (left to right) LP~225-12, HE~2115$-$0709, and LP~758-43. (a)--(c) Photocenter orbits relative to the barycenter (cross) from our fits to the DR4 epoch astrometry, with the direction of motion (arrow); for LP~758-43 the period is fixed to that of \citet{Harris2018}. Gaia measures only the along-scan coordinate, so each transit (points, colored by epoch) is placed at the model position plus its along-scan residual, with its $1\sigma$ uncertainty drawn as a bar along the scan direction (mostly smaller than the symbols). (d)--(f) Along-scan residuals vs.\ epoch. (g)--(i) Posteriors of the dynamical WD mass; the gray band marks the 0.53--0.56\,$\Msun$ core masses at which MIST progenitors become carbon stars (Section~\ref{sec:donor}). (j), (l) Gaia $G$-band photometry folded at the rotation period and binned in phase (large symbols), with the best-fit sinusoid. (k) Lomb--Scargle periodogram for HE~2115$-$0709, with the $10^{-3}$ false-alarm level (dotted line). \label{fig:orbits}}
\end{figure*}

For HE~2115$-$0709 and LP~225-12, the Gaia DR4 two-body orbital solutions \citep{GaiaDR4, Arenou2026} give the photocentric semimajor axis, $a_0$, and the inclination directly (Figure~\ref{fig:orbits}).
The photocenter orbit relates to the masses through $a_0/\varpi = a\left[M_{\rm WD}/(M_{\rm dC}+M_{\rm WD})-\beta\right]$, with $a^3=(M_{\rm dC}+M_{\rm WD})\Porb^2$ (in au, yr, and $\Msun$), where $\beta$ is the fraction of the observed Gaia $G$-band light that comes from the WD.
For LP~225-12 we compute $\beta$ from the WD fitted to the ultraviolet (Section~\ref{sec:wd}), which gives $\beta=0.107$; this ratio is set by the measured ultraviolet flux and the WD temperature, and does not depend on the distance or on the WD mass--radius relation.
For HE~2115$-$0709 and LP~758-43, whose WDs are undetected, $\beta=0$.
We estimated the dC masses from the $M_{K_s}$ relation of \citet{Mann2019}, inflating the uncertainty to 10\% since the relation is calibrated on oxygen-rich M dwarfs, and propagated the full Gaia covariance matrix in a Monte Carlo simulation.
We find $M_{\rm WD}=0.61\pm0.03\,\Msun$ for HE~2115$-$0709 and $0.52\pm0.03\,\Msun$ for LP~225-12.
For a dark companion ($\beta=0$), the orbit of LP~225-12 would instead give $0.38\,\Msun$, so the light of the detected WD must be included.
For HE~2115$-$0709, Gaia DR4 also gives a single-lined spectroscopic orbit ($P=785.7\pm1.3$\,d), whose semi-amplitude, $K_1=12.1\pm6.0$\,km\,s$^{-1}$, matches the 12.4\,km\,s$^{-1}$ predicted by the astrometric orbit, although it is only a $2\sigma$ measurement.

The 11.35\,yr orbit of LP~758-43 is twice as long as the 5.5\,yr DR4 baseline, and Gaia alone constrains its period only to $\gtrsim$4.7\,yr.
We therefore fit the Gaia DR4 epoch astrometry (46 transits) with a Keplerian photocenter orbit plus the five astrometric parameters, adopting the period of \citet{Harris2018} ($11.35\pm0.15$\,yr) as a prior.
The fit gives $a_0=23.3\pm0.5$\,mas, $i=64^\circ$, and $\varpi=6.839\pm0.038$\,mas, with an inclination and node that agree with the ground-based orbit of \citet{Harris2018} and $a_0$ within 5\% of theirs, and $M_{\rm WD}=0.75\pm0.04\,\Msun$.

The inner orbit of LP~225-12 has $a=2.1$\,au, or 17\,mas, so the dC and WD are unresolved by both HST and Chandra; the F225W centroid lies $0\farcs05$ from the Gaia DR4 position.
With the DR4 orbit, the WD mass of LP~225-12 is limited by $M_{\rm dC}$ and $\beta$ rather than by $a_0$: $M_{\rm WD}=0.53\,\Msun$ requires $M_{\rm dC}=0.38\,\Msun$ ($0.5\sigma$ above our estimate) or $\beta\approx0.12$.
The dC mass is a further systematic, because LP~225-12 has a large $K_s$-band excess (Section~\ref{sec:irx}). If that excess is not photospheric, the dC is $\approx$0.8\,mag fainter in $K_s$, $M_{\rm dC}\approx0.25\,\Msun$, and $M_{\rm WD}$ falls to $0.43\,\Msun$.

The dynamical and photometric masses of LP~225-12 test each other.
Both use the measured ultraviolet flux of the WD, but in opposite senses: a larger fitted WD radius raises $\beta$, and so the dynamical mass, but lowers the photometric mass through the mass--radius relation, so their agreement is not forced.
Requiring a single WD to fit both the ultraviolet photometry and the orbit, with $\beta$ computed for each WD mass along the cooling sequence, gives $M_{\rm WD}=0.48\pm0.015\,\Msun$ for our 2\% calibration floor, and $0.49\pm0.02$ to $0.50\pm0.02\,\Msun$ for floors of 3\%--5\%, with a probability of 1\%--4\% that $M_{\rm WD}\geq0.53\,\Msun$ for the latter.
The ground-based orbit of \citet{Harris2018} has the same period and inclination but a larger photocenter orbit, $a_0=14.21\pm0.41$\,mas, which would imply $M_{\rm WD}\approx0.9\,\Msun$ for a dark companion and $\approx1.2\,\Msun$ with $\beta=0.1$.
Such a WD would have a radius of $\lesssim0.01\,\Rsun$ and, at the measured temperature, would be 2--7 times too faint in the ultraviolet.
The two independent Gaia orbits ($a_0=8.0\pm0.7$\,mas in DR3 and $8.340\pm0.023$\,mas in DR4) agree with each other and with the HST photometry, so we adopt them; we have no explanation for the larger ground-based orbit.

\section{System Ages} \label{sec:ages}
A WD cooling age only measures the time since the WD formed.
Because the WD progenitor had to evolve through its entire main-sequence and giant-branch life, and reach the TP-AGB, before it could transfer carbon to the dC, the total age of the system is $\tsys=t_{\rm prog}+\tcool$, where $t_{\rm prog}$ is the pre-WD lifetime of the progenitor.
To estimate $t_{\rm prog}$, we inferred the progenitor mass from the WD mass using the initial--final mass relations (IFMRs) of \citet{ElBadry2018} and \citet{Cummings2018}, and the corresponding lifetime from MIST models \citep{Choi2016} with $[{\rm Fe/H}]=0$, $-1$, and $-2$, since dCs are mostly from metal-poor populations.

For HE~2115$-$0709, the $0.61\,\Msun$ WD implies a progenitor of 1.2--2.5\,$\Msun$ with a lifetime of $\gtrsim$0.4\,Gyr, so that $\tsys\gtrsim2.5$\,Gyr.
For LP~758-43, the $0.75\pm0.04\,\Msun$ WD implies a 2.8--3.5\,$\Msun$ progenitor that lived only 0.2--0.6\,Gyr, so that $\tsys\gtrsim4.3$\,Gyr is set almost entirely by the WD cooling age.
Its thick-disk kinematics suggest an age closer to $\sim$8--10\,Gyr; this is allowed, since the cooling age is only a lower limit, but would require the WD to have cooled for most of that time.
For LP~225-12, the $\approx0.49\,\Msun$ WD (Section~\ref{sec:orbits}) lies at or below the low-mass end of both IFMRs, implying a progenitor of $\lesssim$1\,$\Msun$ with a lifetime of $\sim$11--14\,Gyr at low metallicity.
The IFMRs are calibrated on single stars, however, and in Section~\ref{sec:donor} we instead require the progenitor to have become a carbon star without overflowing its Roche lobe first, which points to 0.85--1.1\,$\Msun$ at $[{\rm Fe/H}]=-2$ and a total age of 5--11\,Gyr.
Even at the $1\sigma$ upper bound on the joint WD mass for a 3\% calibration floor ($0.51\,\Msun$), the IFMRs give $\tsys>6.3$\,Gyr.
We note that mass transfer could have truncated the AGB evolution of the progenitor, producing a WD less massive than the single-star IFMRs predict; in that case the progenitor could have been more massive and shorter lived.
The progenitor still had to reach the TP-AGB and become a carbon star, however, so we consider $\tsys>3$\,Gyr a conservative lower limit.
The total system ages are listed in Table~\ref{tab:props}.

\section{Discussion} \label{sec:disc}
\subsection{Is the White Dwarf the Carbon Donor?} \label{sec:donor}
For a dC to form, its companion must have reached the TP-AGB, dredged up enough carbon for its envelope to become carbon-rich (C/O\,$>1$), and then transferred some of that material to the dC.
This places strong requirements on the progenitor of the WD in LP~225-12, so we first ask whether the WD we see is the remnant of the companion that made the dC.

The UV source is the astrometric companion. The Gaia orbit requires an unseen $\approx0.5\,\Msun$ companion at 2\,au; a main-sequence star of that mass would be brighter than the $0.36\,\Msun$ dC, so it must be a WD, and the WD mass from its radius ($0.47\pm0.02\,\Msun$) agrees with the dynamical mass.
The X-rays also come from this inner pair (Section~\ref{sec:xray}).
The only other source near LP~225-12 in the F225W image is a faint ($m_{\rm F225W}\approx25.6$\,AB) source $2\farcs0$ to the southwest (240\,au projected), which is undetected with ACS/SBC and too faint for Gaia.
From the density of similar F225W sources in the field, the probability of a chance alignment this close is $\approx$2--13\%; a second epoch is needed to test whether it is co-moving.
Even if it were a cool WD in a hierarchical triple, it could not have enriched the dC from its current separation: Bondi--Hoyle accretion from an AGB wind at $\gtrsim$100\,au captures only $\sim10^{-3}$ of the wind, far less than needed.

\begin{figure}
\centering
\includegraphics[width=\columnwidth]{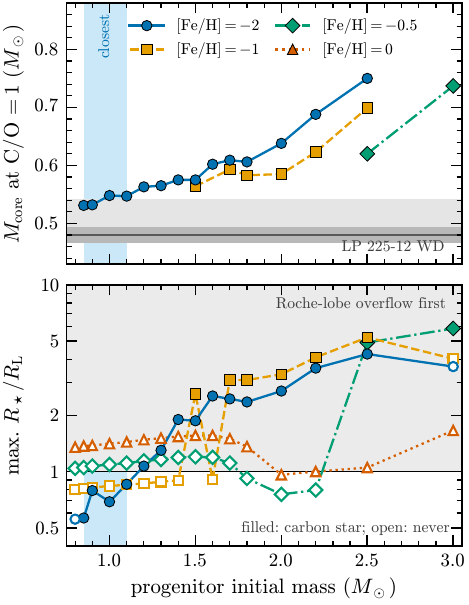}
\caption{Only metal-poor progenitors can have made LP~225-12 a dC. Top: core mass when the surface of each MIST track first reaches C/O\,$=1$; the light and dark gray bands are the dynamical and joint (dynamical and ultraviolet) WD masses of LP~225-12 (Section~\ref{sec:orbits}). Bottom: largest ratio of the progenitor radius to its periastron Roche lobe before C/O\,$=1$ (filled symbols) or, for tracks that never become carbon stars, before the first thermal pulse (open symbols), in the orbit of LP~225-12 evolved back in time. A donor must become a carbon star without first overflowing its Roche lobe (below the line); the 0.85--1.1\,$\Msun$ tracks at $[{\rm Fe/H}]=-2$ (blue shading) come closest. \label{fig:donor}}
\end{figure}

The WD mass is low for a carbon-star progenitor.
Third dredge-up requires a minimum core mass of $\approx0.53$--$0.58\,\Msun$ \citep{Marigo1999}, and at solar metallicity stars become carbon stars only for initial masses $\gtrsim1.65\,\Msun$, leaving WDs of $\gtrsim0.6\,\Msun$ \citep{Marigo2020}.
At low metallicity, there is less oxygen to overcome, and models find third dredge-up and carbon-star formation down to $\approx0.9\,\Msun$ \citep{StancliffeGlebbeek2008, Izzard2009}.
To quantify this for LP~225-12, we used MIST v1.2 evolutionary tracks \citep{Dotter2016, Choi2016} for initial masses of 0.8--3\,$\Msun$ at $[{\rm Fe/H}]=0$, $-0.5$, $-1$, and $-2$.
For each track we measured the core mass at the first thermal pulse and when the surface first reaches C/O\,$=1$, and compared the radius of the progenitor to its Roche lobe \citep{Eggleton1983} at periastron. For the latter, we evolved the current orbit backwards assuming that the mass lost by the progenitor carried away its specific orbital angular momentum, so that $a(M_{\rm WD}+M_{\rm dC})$ is constant.
The results are shown in Figure~\ref{fig:donor}.

Three results stand out.
First, the core mass at the first thermal pulse is $\gtrsim0.50\,\Msun$ in all models, and the lowest core mass at which any model becomes carbon-rich is $0.53\,\Msun$, so the WD in LP~225-12, with a mass of 0.48--0.50\,$\Msun$ (Section~\ref{sec:orbits}), lies at or just below the smallest core mass at which any model becomes carbon-rich.
Second, the MIST models do not form carbon stars at all at solar metallicity, and at $[{\rm Fe/H}]=-1$ and $-0.5$ only for $\geq1.5$ and $\geq2.5\,\Msun$, which leave WDs more massive than the one in LP~225-12.
Third, for the current orbit, progenitors of $\lesssim1.7\,\Msun$ with $[{\rm Fe/H}]\gtrsim-0.5$ would have overflowed their Roche lobes near the tip of the red giant branch, which would have ended their evolution with a helium-core WD and no carbon.
Only at $[{\rm Fe/H}]=-2$ do 0.85--1.2\,$\Msun$ progenitors avoid Roche-lobe overflow on the giant branch, become carbon-rich at core masses of 0.53--0.56\,$\Msun$, and are still inside or close to their Roche lobes when they do.
Of these, the 0.85--1.1\,$\Msun$ progenitors become carbon-rich at the smallest core masses (0.53--0.55\,$\Msun$), closest to the measured WD mass; they reached the TP-AGB after 4--10\,Gyr, so the total age of LP~225-12 is 5--11\,Gyr (Table~\ref{tab:props}).
MIST is known to produce weak third dredge-up, and models with more efficient dredge-up form carbon stars at lower masses and core masses, but they also require low metallicity to do so in $\lesssim1\,\Msun$ stars.

Low metallicity also makes it easier to enrich the dC in carbon.
For a $0.36\,\Msun$ dC that mixes accreted material through the whole star, simple dilution \citep[as in][]{Miszalski2013} with the composition of the carbon-rich MIST ejecta requires accreting only $\approx$0.002--0.04\,$\Msun$ at $[{\rm Fe/H}]=-2$, but $\approx$0.05--0.4\,$\Msun$ at $[{\rm Fe/H}]=-1$.
LP~225-12 is near the fully convective boundary ($\approx0.35\,\Msun$, and lower at low metallicity; \citealt{Feiden2021}), so it may instead have a radiative core; if the accreted material is mixed only through its convective envelope, even less is needed.
The $[{\rm Fe/H}]=-2$ progenitors lose 0.2--0.4\,$\Msun$ of carbon-rich material, so the dC needs to capture only a few percent of it.
However, these progenitors become carbon-rich close to filling their Roche lobes and overflow them shortly afterwards, so little carbon-rich material is lost while the progenitor is well inside its Roche lobe.
The carbon-rich material was therefore most likely transferred through wind Roche-lobe overflow or Roche-lobe overflow near the end of the TP-AGB \citep{Abate2013}, which is also the regime in which the AGB evolution can be truncated, leaving a low-mass WD.

\begin{figure}
\centering
\includegraphics[width=\columnwidth]{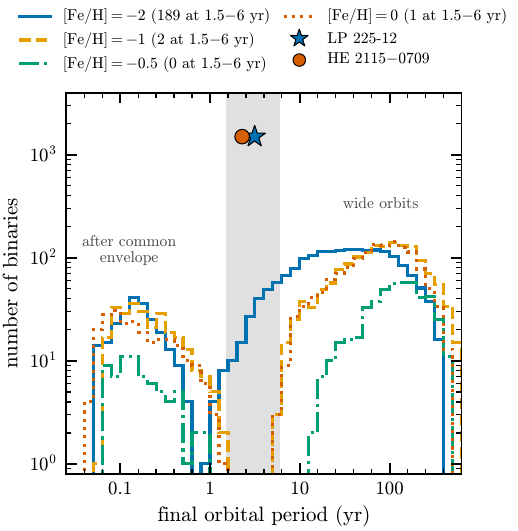}
\caption{Post-AGB orbits like those of our dCs, with enough carbon accreted, arise almost only at low metallicity. Final orbital periods of COSMIC binaries in which the WD progenitor could have become a carbon star, a WD formed, and the dC accreted $\geq0.01\,\Msun$ during the TP-AGB. The gray band marks 1.5--6\,yr, which contains LP~225-12 and HE~2115$-$0709 (symbols); the legend gives the number of binaries in this band out of 12,780 at each metallicity (the grid is uniform in primary mass and log initial period, and is not weighted by the initial mass function or period distribution). \label{fig:cosmic}}
\end{figure}

As a population-level check, we evolved a grid of binaries with COSMIC \citep[v4.3;][]{Breivik2020}, which is based on the binary star evolution code BSE \citep{Hurley2000, Hurley2002} with Bondi--Hoyle wind accretion \citep{BoffinJorissen1988}.
We used primaries of 0.8--3\,$\Msun$, secondaries of 0.36 and 0.58\,$\Msun$, initial periods of $10^2$--$10^{5.5}$\,days, initial eccentricities of 0 and 0.2, and the same four metallicities, and recorded the mass accreted by the secondary while the primary was on the TP-AGB (Figure~\ref{fig:cosmic}).
Binaries that avoid a common envelope and end with periods of 1.5--6\,yr while the secondary accretes $\geq0.01\,\Msun$ during the TP-AGB arise almost exclusively at $[{\rm Fe/H}]=-2$, from primaries of 0.85--1.5\,$\Msun$ that leave WDs of 0.46--0.60\,$\Msun$, bracketing both LP~225-12 and HE~2115$-$0709.
At higher metallicity, BSE either produces a common envelope on the giant branch or leaves the orbit too wide.
However, BSE is known to fail to reproduce the 1--10\,yr periods of barium and CH stars at near-solar metallicity \citep{Izzard2010}, and it circularizes all of these orbits, whereas LP~225-12 has $e=0.096\pm0.005$ \citep{GaiaDR4}, so these results should be treated with caution. The eccentricity is only a weak test of the models, however, because it is small and the circularization timescale depends steeply on the orbital separation and the stellar radii.
Such modest eccentricities at periods of a few years are common among barium, CH, and CEMP-s binaries and remain an open problem; proposed explanations include enhanced mass loss near periastron \citep{BonacicMarinovic2008}, although hydrodynamical simulations find that wind mass transfer usually circularizes the orbit, if slowly \citep{SaladinoPols2019}.

Taken together, the WD in LP~225-12 can be the remnant of the carbon donor only if the system is metal-poor, $[{\rm Fe/H}]\lesssim-1.5$, and its AGB evolution was truncated by mass transfer shortly after the envelope became carbon-rich.
Even the closest MIST donors become carbon-rich at core masses of 0.53--0.55\,$\Msun$, while the joint dynamical and photometric WD mass, 0.48--0.50\,$\Msun$, lies at or just below this.
The AGB must therefore have ended almost as soon as the envelope became carbon-rich, or third dredge-up must be more efficient than in MIST, which lets low-metallicity models become carbon-rich at lower core masses; either way, low metallicity is required.
Its kinematics do not test this low metallicity: with the Gaia DR4 radial velocity, its space velocity of 99\,km\,s$^{-1}$ lies near the thin/thick-disk boundary (Section~\ref{sec:sample}).
This picture makes three testable predictions: the dC should be metal-poor, it should show enhanced $s$-process abundances from the TP-AGB donor, and an ultraviolet spectrum of the WD should give, through its surface gravity, a third, independent mass at or just below $0.53\,\Msun$.
A more precise dynamical mass will need a better dC mass and $\beta$ rather than a longer Gaia baseline.
If instead the $K_s$ excess is not photospheric, so that $M_{\rm dC}\approx0.25\,\Msun$ and $M_{\rm WD}\approx0.43\,\Msun$, the WD would be too light to have been a carbon star, and the origin of the carbon in LP~225-12 would need another explanation.

\begin{figure*}
\centering
\includegraphics[width=\textwidth]{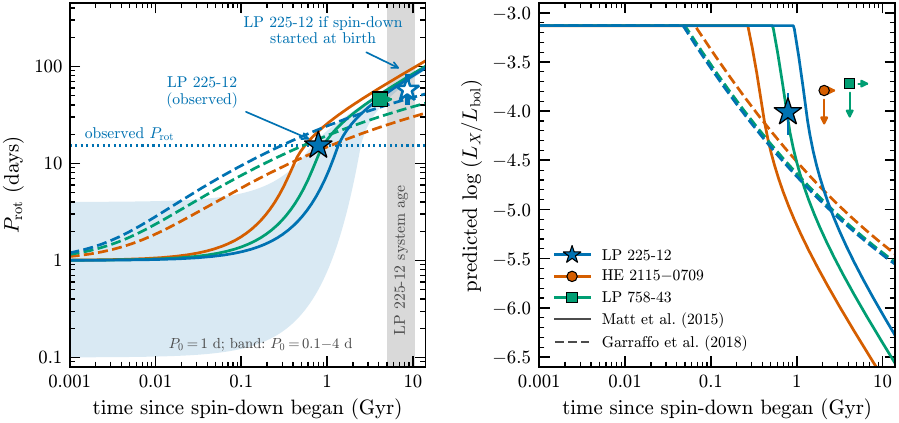}
\caption{Normal magnetic braking after accretion reproduces the rotation of LP~225-12. Left: rotation period vs.\ time since accretion ended, for the \citet{Matt2015} (solid) and \citet{Garraffo2018} (dashed) torques and an initial period of 1\,day; the shaded band spans initial periods of 0.1--4\,days for LP~225-12. The filled star is LP~225-12 at its WD cooling age, and the open star and bar show where it would lie had spin-down begun at the birth of the system (gray band). The square is LP~758-43 at its candidate period and minimum cooling age (arrow). Right: the corresponding $\LxLbol$, with the detection of LP~225-12 and the upper limits for HE~2115$-$0709 and LP~758-43 at their minimum cooling ages. \label{fig:spindown}}
\end{figure*}

\subsection{Accretion Spin-up and Spin-down} \label{sec:spindown}
Combining the rotation period and the system age, the dC in LP~225-12 is rotating much faster than expected for a star of its age.
In the M-dwarf age--rotation calibration of \citet{EngleGuinan2023}, early-M dwarfs rotating at $\sim$20\,days are $\sim$1.6\,Gyr old, while those older than $\sim$8\,Gyr rotate in $\sim$80\,days or longer, and mid-to-late M dwarfs of 7--10\,Gyr rotate in $\sim$120--160\,days.
A normal $\approx0.36\,\Msun$ M dwarf with an age of 5 to 11\,Gyr would therefore be expected to rotate in tens to more than a hundred days, with ${\rm Ro}\gtrsim0.6$ and $\LxLbol\lesssim-5$; instead, LP~225-12 rotates in 15.3\,days with $\LxLbol\approx-4.0$.
Its rotation period corresponds to a gyrochronological age of $\lesssim$1.5\,Gyr, consistent with its WD cooling age of 0.8\,Gyr rather than its total age.
We interpret this as evidence that the dC was spun up by accretion when its companion left the AGB, resetting its rotational clock, and that it has since spun down by normal magnetic braking.

To test whether normal magnetic braking can bring the dC from a spun-up state to its current period in 0.8\,Gyr, we integrated the spin evolution of a $0.36\,\Msun$, $0.35\,R_\odot$ star with the wind-torque prescriptions of \citet{Matt2015} and \citet{Garraffo2018}, using convective turnover times on the same \citet{Wright2018} scale as our Rossby numbers (Figure~\ref{fig:spindown}).
How fast the dC was rotating when accretion ended depends on the accreted mass and its specific angular momentum. Accreting $\Delta M$ with the Keplerian specific angular momentum at the stellar surface gives $\Omega/\Omega_{\rm crit}\approx\Delta M/(0.205\,M_{\rm dC})$, so the $\approx$0.002--0.04\,$\Msun$ needed to make a fully mixed LP~225-12 a dC (Section~\ref{sec:donor}) would spin it up to periods of $\lesssim1.5$\,days, or a few days if it accreted less material or the material carried less angular momentum. Detailed models of wind Roche-lobe overflow onto low-mass stars likewise find that the accretor is spun up to near-critical rotation while gaining only $\sim$2\% of its mass \citep{Sun2024}.
We therefore started the models with periods of 0.1, 1, and 4\,days.
With the \citet{Matt2015} torque, the dC reaches 15.3\,days 0.7--2.5\,Gyr after accretion ends for these initial periods, and has a period of 18\,days at 0.8\,Gyr for an initial period of 4\,days.
With the \citet{Garraffo2018} torque, which includes the effect of magnetic complexity on angular momentum loss, the dC reaches 15.3\,days after only $\approx0.3$\,Gyr for initial periods of 1--4\,days, and has a period of 22\,days at 0.8\,Gyr.
The observed period at the WD cooling age is therefore within a factor of $\approx$1.5 of both models, for initial periods of a few days. For the 0.28\,$R_\odot$ radius implied by the SED, the predicted periods at 0.8\,Gyr become 14 and 26\,days, still within a factor of 1.7.
If the clock had instead started at the birth of the system 5--11\,Gyr ago, both models predict periods of $\approx$40--85\,days, as for field M dwarfs.

These models assume a fixed stellar structure and solid-body rotation, which is reasonable for LP~225-12, near the fully convective boundary, but simplified for the partially radiative $0.58\,\Msun$ dC in HE~2115$-$0709, where accreted angular momentum must also be redistributed between the envelope and the core.
Near this boundary, wide WD+MS binaries show that rotation periods can change by up to a factor of three over a narrow range in temperature \citep{Chiti2024}, and the likely low metallicity of LP~225-12 would slow its spin-down relative to solar-metallicity models \citep{AmardMatt2020}. Both effects are within the factor-of-$\approx$1.5--1.7 agreement between our models and the observed period. With $\tau=135$\,days \citep{Gossage2025}, the predicted periods at 0.8\,Gyr for an initial period of 4\,days become 20\,days \citep{Matt2015} and 41\,days \citep{Garraffo2018}, although neither torque was calibrated with that turnover time.

The two dCs with older WDs fit the same picture.
Their mass transfer ended at least 2.1 and 4.2\,Gyr ago, by which time both braking prescriptions predict periods of $\approx$20--55\,days and $\LxLbol\approx-4.8$ to $-5.8$ (Figure~\ref{fig:spindown}), and the candidate 45.7\,day period of LP~758-43 matches the \citet{Matt2015} prediction at its minimum cooling age (46--55\,days).
Their X-ray limits are consistent with this but exclude only saturated emission: a dC as active as LP~225-12 would also have gone undetected at their distances.
Contamination on the ACIS filters has reduced the soft response \citep{Plucinsky2018}, so the same exposures in Cycle~10 would have given 6--60 times more counts for 10--2\,MK plasmas (from PIMMS) and limits of $\LxLbol\approx-4.5$, but even these would not reach the $-4.8$ to $-5.8$ predicted after Gyr of braking.
Testing the predicted spin-down directly requires deeper observations, or a more sensitive soft X-ray telescope.
Together, the three systems are consistent with dCs in wide orbits behaving like normal M dwarfs whose clocks start at the end of mass transfer: spun up by accretion, they spin down by magnetic braking and fall below $\LxLbol\approx-4$ within $\sim$1--2\,Gyr, consistent with the activity lifetimes of early-M dwarfs \citep{West2008}.
Two caveats apply. First, the WD cooling age equals the time since accretion only if mass transfer ended when the AGB star left the AGB. This is expected for wind mass transfer, and any delay would make the true spin-down time slightly longer than $\tcool$, not shorter. Second, our conclusions rest on a single X-ray detection and rotation period among three dCs, so they remain tentative until larger samples of wide-orbit dCs with WD cooling ages are observed.

\subsection{The Infrared Excess of LP~225-12} \label{sec:irx}
After the joint dC+WD fit, LP~225-12 is 1.35, 2.1, 2.4, 2.6, and 2.9 times brighter than the model in $H$, $K_s$, W1, W2, and W3 (Figure~\ref{fig:sed}); 2MASS, which resolves the field at $\sim2''$, shows the same excess, and there is no other Gaia source within $29''$.
Smaller excesses over the same oxygen-rich models are seen in HE~2115$-$0709 and LP~758-43, so this most likely reflects the poor match of these models to carbon-rich dC photospheres rather than circumstellar dust, which could not produce the $\sim$2500\,K color temperature of the excess.
Because the dC mass is derived from $M_{K_s}$, it is uncertain in either case (0.25--0.36\,$\Msun$; Section~\ref{sec:orbits}), and the bolometric luminosity by $\approx$0.2\,dex (Table~\ref{tab:props}).

\section{Conclusions} \label{sec:conc}
We have presented Chandra X-ray and HST ultraviolet observations of three dC stars in wide astrometric binaries, for which any rapid rotation must be due to accretion rather than tidal locking. We find:
\begin{enumerate}
\item Only LP~225-12 is detected in X-rays, with $\LxLbol=-4.01^{+0.19}_{-0.23}$ (10\,MK). HE~2115$-$0709 and LP~758-43 are not detected, with $\LxLbol<-3.79$ and $<-3.72$. For coronal temperatures $\geq$4\,MK, none of the three dCs is in the saturated regime.
\item LP~225-12 rotates with a period of 15.3\,days, measured independently in ZTF, ATLAS, and Gaia (${\rm Ro}=0.30$), and its X-ray luminosity is consistent with the unsaturated field-star rotation--activity relation. HE~2115$-$0709 shows no rotation signal in ZTF, ATLAS, TESS, or Gaia, and LP~758-43 has a candidate 45.7\,day period in Gaia DR4 photometry (${\rm Ro}=1.1$); neither rotates faster than 5\,days.
\item The WD companion of LP~225-12 is detected in the ultraviolet with $\Teff\approx8200$\,K and a cooling age of 0.8\,Gyr, and its dynamical mass from the Gaia DR4 orbit, $0.52\pm0.03\,\Msun$, agrees with the $0.47\pm0.02\,\Msun$ from its ultraviolet radius; together they give 0.48--0.50\,$\Msun$. The WDs of HE~2115$-$0709 and LP~758-43 are undetected, with dynamical masses of 0.61 and $0.75\,\Msun$ and cooling age limits of $>2.1$ and $>4.2$\,Gyr.
\item Including the progenitor lifetimes, the total system ages are $\gtrsim$2.5--4\,Gyr for all three.
\item The WD in LP~225-12 is the astrometric companion and the likely source of the dC's carbon. Requiring its progenitor to become a carbon AGB star without first overflowing its Roche lobe requires a metal-poor ($[{\rm Fe/H}]\lesssim-1.5$), $\approx$0.85--1.1\,$\Msun$ progenitor whose AGB evolution was truncated by mass transfer soon after it became carbon-rich, and a total age of 5--11\,Gyr.
\item The dC in LP~225-12 is therefore rotating, and is as X-ray active as a field M dwarf of $\sim$1\,Gyr, much faster than expected for its age, consistent with spin-up by accretion $\approx$0.8\,Gyr ago followed by normal spin-down. Standard magnetic-braking models reproduce its period at its WD cooling age to within a factor of $\approx$1.5.
\end{enumerate}
Photometric monitoring with $\sim$1\,ppt precision over several months could confirm the candidate 45.7\,day period of LP~758-43 and measure the $\sim$20--55\,day period predicted for HE~2115$-$0709, whose spot modulation must be below 8\,ppt. Larger samples of wide-orbit dCs with WD cooling ages, together with direct measurements of their rotation, will make it possible to calibrate the spin-down of accretion-rejuvenated stars.

\begin{acknowledgments}
We thank Scott F. Anderson for his contributions to the Chandra proposal and for helpful comments on the manuscript.

Support for this work was provided by the National Aeronautics and Space Administration through Chandra Award Number GO4-25003X
issued by the Chandra X-ray Center, which is operated by the Smithsonian Astrophysical Observatory for and on behalf of the National Aeronautics Space Administration under contract NAS8-03060.

Support for HST program GO-17574 was provided by NASA through grant HST-GO-17574.001-A from the Space Telescope Science Institute, which is operated by the Association of Universities for Research in Astronomy, Inc., under NASA contract NAS 5-26555.

The scientific results reported in this article are based on observations made by the Chandra X-ray Observatory and the NASA/ESA Hubble Space Telescope.

The HST data presented in this article were obtained from the Mikulski Archive for Space Telescopes (MAST) at the Space Telescope Science Institute. The specific observations analyzed can be accessed via \dataset[doi:10.17909/rd5r-4e38]{https://doi.org/10.17909/rd5r-4e38}.

This work has made use of data from the Asteroid Terrestrial-impact Last Alert System (ATLAS) project. The Asteroid Terrestrial-impact Last Alert System (ATLAS) project is primarily funded to search for near earth asteroids through NASA grants NN12AR55G, 80NSSC18K0284, and 80NSSC18K1575; byproducts of the NEO search include images and catalogs from the survey area. This work was partially funded by Kepler/K2 grant J1944/80NSSC19K0112 and HST GO-15889, and STFC grants ST/T000198/1 and ST/S006109/1. The ATLAS science products have been made possible through the contributions of the University of Hawaii Institute for Astronomy, the Queen's University Belfast, the Space Telescope Science Institute, the South African Astronomical Observatory, and The Millennium Institute of Astrophysics (MAS), Chile.

This paper includes data collected by the TESS mission, which are publicly available from the Mikulski Archive for Space Telescopes (MAST). Funding for the TESS mission is provided by NASA's Science Mission Directorate.

This work has made use of data from the European Space Agency (ESA) mission Gaia (\url{https://www.cosmos.esa.int/gaia}), processed by the Gaia Data Processing and Analysis Consortium (DPAC, \url{https://www.cosmos.esa.int/web/gaia/dpac/consortium}). Funding for the DPAC has been provided by national institutions, in particular the institutions participating in the Gaia Multilateral Agreement.

This publication makes use of data products from the Two Micron All Sky Survey, which is a joint project of the University of Massachusetts and the Infrared Processing and Analysis Center/California Institute of Technology, funded by NASA and the National Science Foundation, and from the Wide-field Infrared Survey Explorer, which is a joint project of the University of California, Los Angeles, and the Jet Propulsion Laboratory/California Institute of Technology, funded by NASA.

This work is based in part on observations made with the NASA Galaxy Evolution Explorer, operated for NASA by the California Institute of Technology under NASA contract NAS5-98034.

This work is based in part on observations obtained with the Samuel Oschin Telescope 48-inch and the 60-inch Telescope at the Palomar Observatory as part of the Zwicky Transient Facility project. ZTF is supported by the National Science Foundation under Grants No. AST-1440341 and AST-2034437 and a collaboration including current partners Caltech, IPAC, the Oskar Klein Center at Stockholm University, the University of Maryland, University of California, Berkeley, the University of Wisconsin at Milwaukee, University of Warwick, Ruhr University, Cornell University, Northwestern University and Drexel University. Operations are conducted by COO, IPAC, and UW.

The Pan-STARRS1 Surveys (PS1) and the PS1 public science archive have been made possible through contributions by the Institute for Astronomy, the University of Hawaii, the Pan-STARRS Project Office, the Max-Planck Society and its participating institutes, the Max Planck Institute for Astronomy, Heidelberg and the Max Planck Institute for Extraterrestrial Physics, Garching, The Johns Hopkins University, Durham University, the University of Edinburgh, the Queen's University Belfast, the Harvard-Smithsonian Center for Astrophysics, the Las Cumbres Observatory Global Telescope Network Incorporated, the National Central University of Taiwan, the Space Telescope Science Institute, the National Aeronautics and Space Administration under Grant No. NNX08AR22G issued through the Planetary Science Division of the NASA Science Mission Directorate, the National Science Foundation Grant No. AST-1238877, the University of Maryland, Eotvos Lorand University (ELTE), the Los Alamos National Laboratory, and the Gordon and Betty Moore Foundation.

Funding for the Sloan Digital Sky Survey IV has been provided by the Alfred P. Sloan Foundation, the U.S. Department of Energy Office of Science, and the Participating Institutions. SDSS-IV acknowledges support and resources from the Center for High Performance Computing at the University of Utah. The SDSS website is www.sdss4.org. SDSS-IV is managed by the Astrophysical Research Consortium for the Participating Institutions of the SDSS Collaboration including the Brazilian Participation Group, the Carnegie Institution for Science, Carnegie Mellon University, Center for Astrophysics $|$ Harvard \& Smithsonian, the Chilean Participation Group, the French Participation Group, Instituto de Astrof\'isica de Canarias, The Johns Hopkins University, Kavli Institute for the Physics and Mathematics of the Universe (IPMU) / University of Tokyo, the Korean Participation Group, Lawrence Berkeley National Laboratory, Leibniz Institut f\"ur Astrophysik Potsdam (AIP), Max-Planck-Institut f\"ur Astronomie (MPIA Heidelberg), Max-Planck-Institut f\"ur Astrophysik (MPA Garching), Max-Planck-Institut f\"ur Extraterrestrische Physik (MPE), National Astronomical Observatories of China, New Mexico State University, New York University, University of Notre Dame, Observat\'ario Nacional / MCTI, The Ohio State University, Pennsylvania State University, Shanghai Astronomical Observatory, United Kingdom Participation Group, Universidad Nacional Aut\'onoma de M\'exico, University of Arizona, University of Colorado Boulder, University of Oxford, University of Portsmouth, University of Utah, University of Virginia, University of Washington, University of Wisconsin, Vanderbilt University, and Yale University.

This work has also made use of the SVO Theory and Filter Profile Services.
\end{acknowledgments}

\begin{contribution}

B.R.R.\ led the Chandra and HST proposals, the data analysis and modeling, and the writing of the manuscript. A.R.\ contributed to the reduction and analysis of the Chandra and HST data. L.B.F.R.\ contributed to the analysis of the ZTF and TESS light curves and the photometric period searches. A.S.\ contributed to the binary population synthesis simulations and their analysis. P.J.G., R.M., and J.J.D.\ contributed to the observing proposals, discussions, and interpretation of the results, and reviewed the manuscript.

\end{contribution}

\facilities{CXO (ACIS), HST (WFC3, ACS), Gaia, PO:1.2m (ZTF), ATLAS, TESS, PS1, Sloan, 2MASS, WISE, GALEX}
\software{Astropy \citep{astropy:2022}, CIAO \citep{CIAO}, lightkurve \citep{Lightkurve2018}, unpopular \citep{Hattori2022}, TGLC \citep{HanBrandt2023}, Matplotlib, Numpy, photutils \citep{photutils}, Scipy, Sherpa, stsynphot \citep{stsynphot}, WDPhotTools, MIST \citep{Dotter2016, Choi2016}, COSMIC \citep{Breivik2020}}

\bibliography{refs}{}
\bibliographystyle{aasjournalv7.1}

\end{document}